\documentclass[twocolumn,english,aps,pre,twocolumn,superscriptaddress,showkeys,showpacs]{revtex4-1}
\usepackage[T1]{fontenc}
\usepackage[utf8]{inputenc}
\usepackage{color}
\usepackage{babel}
\usepackage{array}
\usepackage{booktabs}
\usepackage{braket}
\usepackage{multirow}
\usepackage{amsmath}
\usepackage{amssymb}
\usepackage{graphicx}
\usepackage{float}
\PassOptionsToPackage{normalem}{ulem}
\usepackage{ulem}
\usepackage[unicode=true,pdfusetitle,
 bookmarks=true,bookmarksnumbered=false,bookmarksopen=false,
 breaklinks=false,pdfborder={0 0 1},backref=false,colorlinks=false]
 {hyperref}

\makeatletter

\hypersetup{
    colorlinks=true,
    linkcolor=red,
    citecolor=blue,
    filecolor=blue,      
    urlcolor=blue,
}
\makeatother

\begin{document}
\title{Shortcuts to Adiabaticity in Quantum Otto Engines via Time-Rescaled Driving}

\author{H.~Sanchez}
\affiliation{Instituto de Física de São Carlos, Universidade de São Paulo, Caixa Postal 369, 13560-970, São Carlos - SP, Brazil}

\author{L.~F.~Alves~da~Silva}
\affiliation{Instituto de Física de São Carlos, Universidade de São Paulo, Caixa Postal 369, 13560-970, São Carlos - SP, Brazil}

\author{Bert\'{u}lio de Lima Bernardo}
\address{Departamento de Física, Universidade Federal da Paraíba, 58051-900 João Pessoa, PB, Brazil}

\author{Lais dos A. de J. Silva}
\affiliation{Centro Brasileiro de Pesquisas Físicas,
Rua Dr. Xavier Sigaud 150, 22290-180 Rio de Janeiro, Rio de Janeiro, Brazil}

\author{M.~H.~Y.~Moussa}
\affiliation{Instituto de Física de São Carlos, Universidade de São Paulo, Caixa Postal 369, 13560-970, São Carlos - SP, Brazil}

\author{Alexandre M. de Souza}
\affiliation{Centro Brasileiro de Pesquisas Físicas,
Rua Dr. Xavier Sigaud 150, 22290-180 Rio de Janeiro, Rio de Janeiro, Brazil}

\author{Roberto S. Sarthour}
\affiliation{Centro Brasileiro de Pesquisas Físicas,
Rua Dr. Xavier Sigaud 150, 22290-180 Rio de Janeiro, Rio de Janeiro, Brazil}

\author{Ivan S. Oliveira}
\affiliation{Centro Brasileiro de Pesquisas Físicas,
Rua Dr. Xavier Sigaud 150, 22290-180 Rio de Janeiro, Rio de Janeiro, Brazil}

\author{Norton~G.~de~Almeida}
\affiliation{Instituto de Física de São Carlos, Universidade de São Paulo, Caixa Postal 369, 13560-970, São Carlos - SP, Brazil}

\affiliation{Instituto de Física, Universidade Federal de Goiás, 74.001-970, Goiânia - GO, Brazil}


\begin{abstract}
We study a quantum Otto engine in which the unitary expansion and compression strokes are accelerated via a time-rescaling (TR) shortcut to adiabaticity. The TR method implements the shortcut through time reparametrization and amplitude modulation of the reference control fields, requiring no additional fields or auxiliary counterdiabatic terms. The construction is state independent and requires no knowledge of the instantaneous energy spectrum. Using a two-level working medium (qubit), we benchmark TR against fast non-STA driving at the same physical stroke duration and quantify the resulting extracted work, internal-friction (dissipated work), efficiency, and power. We find that TR restores adiabatic-like outcomes at finite times, strongly suppressing dissipated work while preserving efficiency and boosting power by reducing the cycle duration. The required control amplification is directly set by the time map derivative and remains compatible with realistic experimental constraints in the regime explored.
\end{abstract}

\maketitle

\textit{Introduction.} Shortcuts to adiabaticity (STA) are control protocols designed to
reproduce the outcome of slow adiabatic driving in a shorter time
\cite{guery2019shortcuts,torrontegui2013shortcuts}. Under sufficiently slow driving, a system initialized in an instantaneous eigenstate follows the corresponding eigenstate as the Hamiltonian changes, provided the relevant spectral gap remains open \cite{messiah,albash}. Long protocols, however, increase exposure to decoherence and limit repetition rates. These constraints motivate faster protocols that suppress unwanted
nonadiabatic excitations.

Several approaches have been developed to achieve this goal.
Transitionless quantum driving (TQD) adds a counterdiabatic term
that cancels transitions between instantaneous eigenstates
\cite{demirplak2003adiabatic,demi2,berry2009transitionless,santos2020optimizing}.
Invariant-based inverse engineering uses dynamical invariants to
design control trajectories that satisfy prescribed boundary
conditions \cite{lewis1969exact,chen2010fast,chen2011lewis}.
Fast-forward methods construct a modified drive that reproduces
a target evolution on a shorter time scale
\cite{masuda2010fast,torrontegui2012shortcuts}.
Boundary-cancellation methods suppress final nonadiabatic errors by
imposing smoothness conditions at the protocol endpoints
\cite{lidar2009adiabatic,wiebe2012improved}.
Experimental applications range from high-fidelity state preparation
and accelerated population transfer in cold atoms
\cite{bason2012high,malossi2013quantum,du2016experimental} to fast transport of trapped ions \cite{an2016shortcuts},
high-fidelity quantum gates in superconducting circuits
\cite{wang2018experimental}, coherent control of solid-state spins
\cite{zhou2017accelerated}, and suppression of quantum friction
in finite-time thermodynamic processes \cite{deng2018superadiabatic}.

The unitary strokes of a quantum Otto engine illustrate a central
challenge of finite-time thermodynamics. Slow driving preserves
the instantaneous energy populations, but the cycle power vanishes
as the stroke durations approach the quasistatic limit. Shortening
the strokes can induce transitions that generate internal friction
and reduce the extracted work
\cite{rezek2006irreversible,Plastina2014}.
STA can recover the adiabatic work output in finite time. In
harmonic-oscillator Otto engines, this allows operation at finite
power while eliminating internal friction during expansion and
compression \cite{deng2013boosting,campo2014more}. Theoretical studies have also
extended STA to Otto engines with many-body working media
\cite{hartmann2020many}.

The thermodynamic benefit of a shortcut depends on the resources
required to implement it. For transitionless quantum driving,
Campbell and Deffner established a relation between the protocol
speed, the quantum speed limit, and the energetic cost of the
counterdiabatic control \cite{campbell2017trade}. Counterdiabatic
driving can also introduce additional work fluctuations
\cite{funo2017universal}. In quantum Otto engines, accounting for the
control cost can change the assessed gains in efficiency and power
\cite{abah2018performance,abah2019shortcut}. This motivates the study
of shortcuts whose control requirements can be quantified and
implemented with the available experimental controls.

Experimentally, superadiabatic control has been used to suppress
quantum friction during finite-time expansion and compression of
a unitary Fermi gas \cite{deng2018superadiabatic}. Santos et al.~\cite{santos2020optimizing} experimentally demonstrated
generalized transitionless quantum driving in nuclear magnetic
resonance (NMR), including its application to a single-qubit phase gate. Huang et al.\ experimentally demonstrated robust single-qubit gates
on a superconducting processor by reparametrizing time to reshape
optimized control pulses into smooth waveforms~\cite{huang2026optimal}.
Shende et al.\ investigated a spin quantum Otto engine on an NMR
processor, using an auxiliary counterdiabatic term to suppress
transitions during the unitary strokes~\cite{shende2024experimental}.

\begin{figure}[t]
  \centering
  \includegraphics[width=\columnwidth]{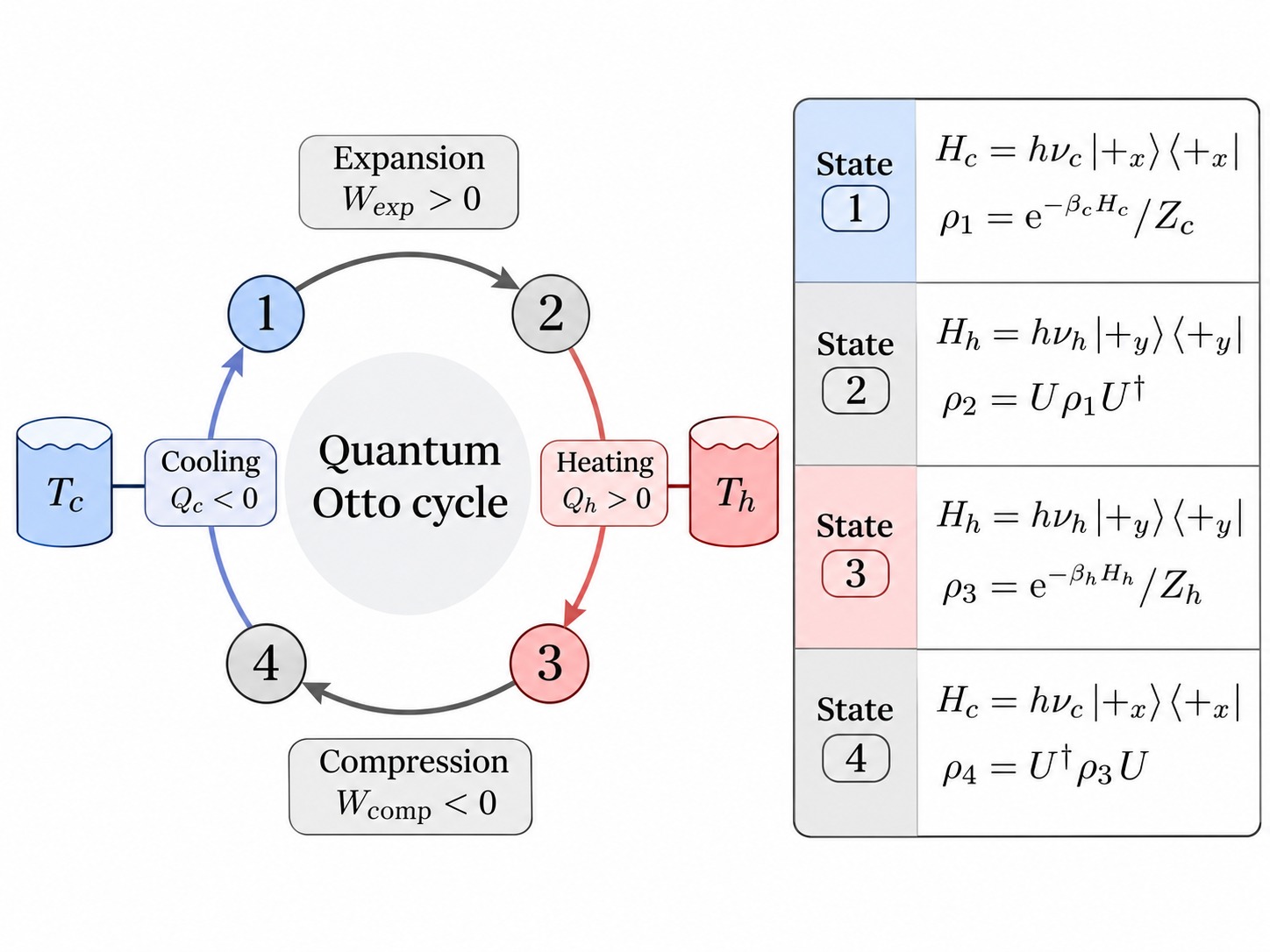}
  \caption{Schematic of the four strokes of the quantum Otto cycle.
  Gray arrows denote the isolated unitary strokes, expansion
  ($1\to2$) and compression ($3\to4$). The red arrow denotes
  isochoric heating ($2\to3$), during which the working medium
  absorbs heat $Q_h>0$ from the hot reservoir at temperature $T_h$.
  The blue arrow denotes isochoric cooling ($4\to1$), during which
  the working medium releases heat to the cold reservoir at
  temperature $T_c$ ($Q_c<0$). The table lists the Hamiltonian
  and density operator at each of the four states.}
  \label{fig:1}
\end{figure}

In this work, we use time rescaling (TR) to accelerate the expansion
and compression strokes of a spin quantum Otto engine implemented
by NMR, as illustrated in
Fig.~\ref{fig:1}. TR modulates the existing control fields to
reproduce the reference unitary evolution in a shorter time
\cite{bernardo2020time}. Crucially, the accelerated dynamics
preserve the entire reference trajectory in Hilbert space,
including all intermediate states, through a reparametrization
of time
\cite{montenegro2026shortcuts}. Thus, when the reference drive is
adiabatic to the desired accuracy, the rescaled drive retains
that accuracy while traversing the same trajectory faster,
for any initial state and without requiring spectral information.
Because TR uses only the control operators of the reference drive,
the efficiency calculation requires no separate contribution
associated with an auxiliary counterdiabatic term.

We benchmark TR against a fast drive at the same physical stroke
duration and quantify extracted work, internal friction, efficiency,
and unitary-time power, defined as the extracted work divided by
the combined duration of the two unitary strokes. In the
experimental Otto protocol, TR shortens each unitary stroke by a
factor of four relative to the corresponding reference drive. Over
the range explored, the highest unitary-time power occurs at
efficiencies close to the ideal Otto value.

\textit{Quantum Otto Cycle.}
We consider a quantum Otto engine whose working medium is a two-level
system (TLS) alternately coupled to cold and hot thermal reservoirs at
temperatures $T_c$ and $T_h$, respectively, with
$T_h > T_c$~\cite{Peterson2019,Assis2019}.
In our NMR implementation, the TLS is encoded in the $^{13}\mathrm{C}$
nuclear spin of $^{13}\mathrm{C}$-labeled chloroform dissolved in
acetone-$d_6$.
The cycle consists of four strokes, as shown in Fig.~\ref{fig:1}.
During the two unitary strokes, the system is decoupled from the
reservoirs and driven by a time-dependent Hamiltonian.
During the two isochoric strokes, the system exchanges heat with the
corresponding reservoir while its Hamiltonian is held fixed.

\medskip

\noindent \emph{Unitary strokes: expansion and compression.}
The endpoint Hamiltonians are
\begin{equation}
  H_c=-\frac{\hbar\omega_c}{2}\sigma_x,
  \quad
  H_h=-\frac{\hbar\omega_h}{2}\sigma_y,
  \quad \omega_j=2\pi\nu_j \quad (j=c,h).
\end{equation}
The expansion takes the working spin from $H_c$ to $H_h$, and the
compression takes it from $H_h$ to $H_c$. The ground states of $H_c$
and $H_h$ are $|+x\rangle$ and $|+y\rangle$, respectively. The reference
expansion is generated by

\begin{equation}
  H_{\rm exp}^{\rm ref}(t)
  = -\frac{\hbar\omega(t)}{2}
    \bigl[\cos\theta(t)\,\sigma_x+\sin\theta(t)\,\sigma_y\bigr],
\end{equation}
where $\theta(t)=\pi t/(2t_f)$ and
$\omega(t)=\omega_c+(\omega_h-\omega_c)t/t_f$ for $0\le t\le t_f$.
The reference compression traverses the same ramp in reverse order,
$H_{\rm comp}^{\rm ref}(t)=H_{\rm exp}^{\rm ref}(t_f-t)$.

The expansion and compression start in the Gibbs states
$\rho_1=e^{-\beta_c H_c}/Z_c$ and $\rho_3=e^{-\beta_h H_h}/Z_h$,
respectively, where $Z_j=\operatorname{Tr}(e^{-\beta_j H_j})$
and $\beta_j=1/(k_B T_j)$ for $j\in\{c,h\}$.
The final states are $\rho_2=U_{\rm exp}\rho_1 U_{\rm exp}^\dagger$
and $\rho_4=U_{\rm comp}\rho_3 U_{\rm comp}^\dagger$, where $U_s=\mathcal{T}_+\exp\!\left[
    -\frac{i}{\hbar}\int_0^{\tau_f}H_s(\tau)\,\mathrm{d}\tau
  \right],$
with implemented Hamiltonian $H_s(\tau)$, stroke duration $\tau_f$, and time-ordering operator $\mathcal{T}_+$.

\textit{Time-rescaled driving.}
Each reference Hamiltonian $H_s^{\rm ref}(t)$, with
$s\in\{\rm exp,\rm comp\}$ and $t\in[0,t_f]$, is implemented over
$\tau\in[0,\tau_f]$ using the time map $t=f(\tau)$ and the Hamiltonian
$H_s^{\rm TR}(\tau)=f'(\tau)H_s^{\rm ref}[f(\tau)]$
\cite{bernardo2020time}. For the qubit expansion stroke, this gives
\begin{equation}
H^{TR}_{\mathrm{exp}}(\tau)
=-\frac{\hbar\,\omega\!\bigl[f(\tau)\bigr]}{2}\,f'(\tau)
\left[
\cos\theta(\tau)\,\sigma_{x}
+\sin\theta(\tau)\,\sigma_{y}
\right],
\label{eq:hamiltonian}
\end{equation}
with
\begin{equation}
\theta(\tau)=\frac{\pi\,f(\tau)}{2t_f},
\label{eq:theta}
\end{equation}
and
\begin{equation}
f(\tau)=a\tau-\frac{t_f}{2\pi a}(a-1)
\sin\!\left(\frac{2\pi a}{t_f}\tau\right).
\label{eq:fmap}
\end{equation}
Here $a$ is the speed-up factor and $\tau_f=t_f/a$. The map reduces
to $f(\tau)=\tau$ for $a=1$, while $a>1$ shortens the protocol.

To quantify the effect of time rescaling, we compare TR with a
fast drive obtained by compressing the reference protocol to the
same physical duration $\tau_f=t_f/a$ without the TR prefactor.
Starting from the ground state of the initial reference Hamiltonian,
we solve the Schr\"odinger equation for each drive and evaluate $F(\tau)=\bigl|\langle\psi_{\rm ad}(t_f)\,|\,\psi(\tau)\rangle\bigr|^2,$
where $|\psi_{\rm ad}(t_f)\rangle$ is the ground state of the final
reference Hamiltonian. The final fidelity $F(\tau_f)$ can also be
determined by qubit state tomography.

\begin{figure}[t]
  \centering
  \includegraphics[width=\columnwidth]{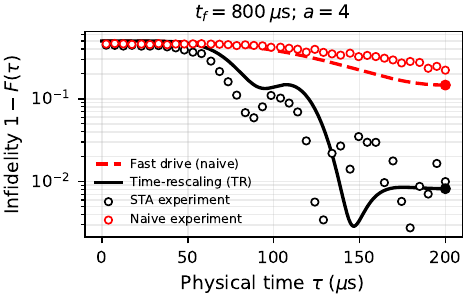}
  \caption{\label{fig:infidelity_apples2apples}
  Controlled STA benchmark at fixed physical duration $\tau_f=t_f/a$.
  We plot the infidelity $1-F(\tau)$ (log scale) with
  $F(\tau)=|\langle \psi_{\rm ad}(t_f)|\psi(\tau)\rangle|^2$, where
  $|\psi_{\rm ad}(t_f)\rangle$ is the ground state of the reference Hamiltonian
  at the end of the slow (adiabatic) protocol.
  The TR protocol (black solid) drives the system close to the adiabatic target
  within the short time $\tau\in[0,\tau_f]$, whereas a naive time-compressed
  drive (red dashed) remains far from the target. Markers indicate the final-time
  values at $\tau=\tau_f$ (here $a=4$).}
\end{figure}

Figure~\ref{fig:infidelity_apples2apples} compares the experimental
infidelities of two drives relative to the same adiabatic target.
Both drives are derived from a reference protocol of duration
$t_f=800\,\mu\mathrm{s}$ and implemented in
$\tau_f=200\,\mu\mathrm{s}$.  The naive fast drive is unrescaled ($a=1$) and completes the full
control ramp in the same physical duration, $\tau_f=200\,\mu\mathrm{s}$. The lower final
infidelity measured for the TR drive demonstrates its advantage
at fixed stroke duration. In the ideal unitary dynamics, TR
reproduces the final propagator of the $800\,\mu\mathrm{s}$ reference
drive in $200\,\mu\mathrm{s}$.

We then quantify the thermodynamic impact of the TR protocol in the
Otto cycle described above. The qubit is initialized in the thermal steady state of the cold
reservoir, corresponding to the equilibrium state of the initial Hamiltonian
$H(0)=H_c$. It then evolves through the standard sequence of unitary strokes
(expansion and compression) and dissipative thermalization stages. At each stage,
we compute the internal energy $\langle H\rangle=\mathrm{Tr}[H\rho]$, and obtain work
and heat from the standard partition $\dot W=\mathrm{Tr}[\dot H\rho]$ and
$\dot Q=\mathrm{Tr}[H\dot\rho]$ \cite{alicki1979}.
The dissipated work is defined operationally as the deviation from the ideal
adiabatic work along each unitary stroke (evaluated analytically for the same
endpoints), and the total entropy production $\Sigma$ is obtained from the
corresponding balance with the bath inverse temperatures (see Supplemental Material). In this way, the performance of TR can be assessed directly in terms of
cycle observables---extracted work, efficiency, entropy production, and power---while the
state-preparation benchmark in Fig.~\ref{fig:infidelity_apples2apples} provides the
experimental benchmark that TR indeed realizes a STA.

\textit{Experimental implementation and extraction of cycle observables.} 
For a two-level Gibbs state with gap
$h\nu_j$, the excited-state populations $p_{e,j}$ define the nominal inverse spin
temperatures through
\begin{equation}
  \beta_j^{\rm nom}
  =\frac{1}{h\nu_j}\ln\!\left(\frac{1-p_{e,j}}{p_{e,j}}\right),
  \qquad j\in\{c,h\}.
\end{equation}

For the Otto-cycle data, the time-rescaled control was implemented
with $a=4$, using reference durations $t_f$ between $200$ and
$800\,\mu\mathrm{s}$ and corresponding physical durations
$\tau_f=t_f/a$ between $50$ and $200\,\mu\mathrm{s}$ per unitary
stroke.
We used the NMR pulse sequences as reported by Peterson et al.~\cite{Peterson2019}.
For the spin Otto cycle, we performed the experiments on a Bruker
Avance Neo 500 MHz NMR spectrometer, using the ${}^{13}\mathrm{C}$
nuclear spin of ${}^{13}\mathrm{C}$-labeled chloroform dissolved in
acetone-$d_6$ as the working medium. The Larmor frequencies of the
${}^{13}\mathrm{C}$ and ${}^{1}\mathrm{H}$ spins were approximately
$125\,\mathrm{MHz}$ and $500\,\mathrm{MHz}$, respectively, and the
scalar coupling between them was $J\simeq 215.1\,\mathrm{Hz}$.
The cold and hot energy gaps were $h\nu_c$ and $h\nu_h$, with
$\nu_c=2.0\,\mathrm{kHz}$ and $\nu_h=3.6\,\mathrm{kHz}$.
We used the ${}^{1}\mathrm{H}$ spin as an ancilla to implement
the hot isochore. The nominal excited-state populations were
$p_{e,c}\simeq 0.222$ and $p_{e,h}\simeq 0.409$, corresponding
to $k_BT_c=6.6\,\mathrm{peV}$ and $k_BT_h=40.5\,\mathrm{peV}$,
respectively. Time rescaling was applied to the RF waveforms
that implement the expansion and compression strokes. The pulse sequence
and the settings used for the reference, time-rescaled, and fast
non-STA drives are detailed in the Supplemental Material.


The states at each stage of the cycle were characterized using standard single-qubit quantum state tomography of the ${}^{13}\mathrm{C}$ spin~\cite{leskowitz2004state}. Owing to experimental imperfections, direct tomographic reconstruction can yield unphysical density matrices. We therefore used maximum-likelihood estimation to obtain physical density matrices consistent with the experimental data. For each run, the endpoint energies were obtained
as $E_i=\operatorname{Tr}(H_i\rho_i)$, with
$H_1=H_4=H_c$ and $H_2=H_3=H_h$. We then evaluated
\begin{align}
  W_{\rm exp} &= E_2-E_1, &
  W_{\rm comp} &= E_4-E_3,\\
  Q_h &= E_3-E_2, &
  Q_c &= E_1-E_4.
\end{align}
With heat positive into the working medium and work positive
when done on it, the extracted work is
$W_{\rm out}=-(W_{\rm exp}+W_{\rm comp})$. For engine operation,
the efficiency is $\eta=W_{\rm out}/Q_h$. The unitary-time power
is $P_{\rm u}=W_{\rm out}/(2\tau_f)$. For the closed-cycle
entropy production reported in Fig.~3, we used
$\Sigma=-\beta_h^{\rm nom}Q_h-\beta_c^{\rm nom}Q_c$.
The markers and error bars in Figs.~3 and 4 show the mean and
one sample standard deviation of the corresponding quantities
evaluated across five runs.

\begin{figure}[t]
  \centering
  \includegraphics[width=0.95\columnwidth]{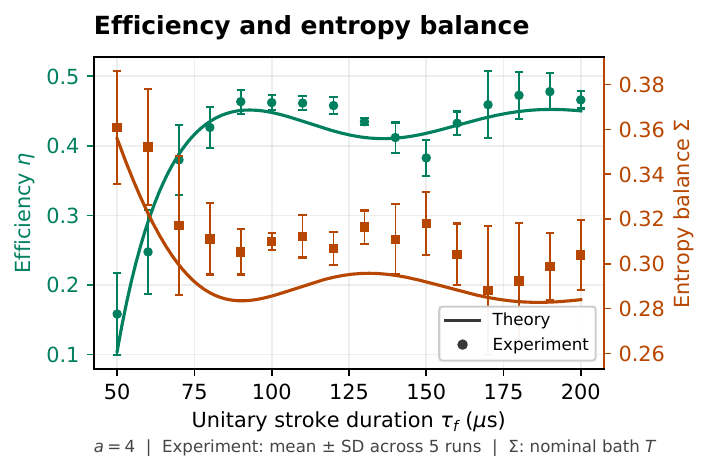}
  \caption{Efficiency $\eta$ (left axis, green) and entropy production
$\Sigma$ (right axis, orange) as functions of the physical duration
$\tau_f$ of each unitary stroke in the time-rescaled Otto cycle
($a=4$). Solid lines show theoretical predictions. Circles and
squares show the experimental means for $\eta$ and $\Sigma$,
respectively. Error bars indicate one standard deviation across
five runs. The entropy production is evaluated using the nominal
bath temperatures. In the naive implementation, the corresponding
durations range from $200\,\mu\mathrm{s}$ to $800\,\mu\mathrm{s}$,
with the maximum efficiency attained at $800\,\mu\mathrm{s}$. The theoretical efficiency of the unrescaled reference protocol
($a=1$) is shown in the Supplemental Material for stroke durations
from $200$ to $800\,\mu\mathrm{s}$. These durations correspond to
the reference durations $t_f=4\tau_f$ of the time-rescaled strokes
shown here.}
  \label{fig:eta_and_entropy_vs_time}
\end{figure}
Figure~\ref{fig:eta_and_entropy_vs_time} summarizes the thermodynamic
performance of the time-rescaled Otto cycle ($a=4$) as a function of
the physical duration $\tau_f=t_f/a$ of each unitary stroke. The
efficiency $\eta$ (left axis, green) increases sharply at short
durations and then exhibits oscillations around high values.
For comparison, the ideal Otto efficiency for the frequencies
used here is $\eta_{\rm Otto}=1-\nu_c/\nu_h\simeq0.444$,
providing a benchmark for the efficiencies shown.
The entropy production $\Sigma$ (right axis, orange) \cite{spohn1978entropy,Plastina2014,batalhao2015irreversibility}, evaluated using
the nominal bath temperatures, displays a complementary trend:
the low-efficiency regime at short durations is accompanied by
a larger entropy production \cite{matos2023quantum}. The nonmonotonic dependence on duration
reflects the coherent finite-time dynamics of the unitary strokes.
Solid lines represent theoretical predictions, whereas symbols
show experimental means, with error bars indicating one standard
deviation across five runs. The model captures the main trends,
although quantitative discrepancies remain, particularly in
$\Sigma$. The physical durations shown, from $50$ to
$200\,\mu\mathrm{s}$, correspond to nominal unrescaled durations
$t_f=a\tau_f$ from $200$ to $800\,\mu\mathrm{s}$. Thus, the TR
implementation accesses the corresponding nominal evolution
in one quarter of the unitary-stroke duration. Any resulting
enhancement of the cycle power also depends on the durations
of the isochoric strokes.

\begin{figure}[t]
  \centering
  \includegraphics[width=\columnwidth]{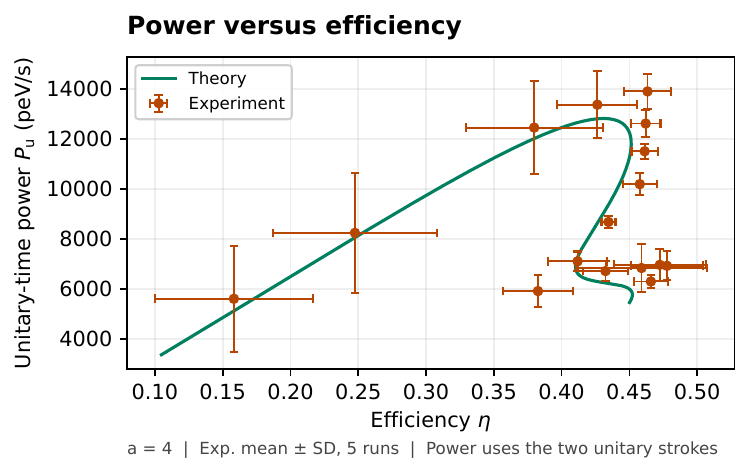}
  \caption{Power--efficiency relation for the time-rescaled Otto
  cycle ($a=4$). The unitary-time power
  $P_{\rm u}=W_{\rm out}/(2\tau_f)$ is plotted against the
  efficiency $\eta$ as the physical duration $\tau_f$ of each
  unitary stroke is varied. This definition of power includes
  only the durations of the two unitary strokes and excludes
  the isochoric strokes. The solid green curve shows theoretical
  predictions, and orange circles show experimental means
  across five runs. Horizontal and vertical error bars indicate
  one standard deviation in efficiency and unitary-time power,
  respectively.}
  \label{fig:power_efficiency_plane}
\end{figure}

To quantify the effect of the speedup, Fig.~\ref{fig:power_efficiency_plane}
shows the unitary-time power $P_{\rm u}=W_{\rm out}/(2\tau_f)$
versus efficiency $\eta$ for the time-rescaled Otto cycle ($a=4$)
as the physical stroke duration $\tau_f$ is varied. The solid curve
shows theoretical predictions, and the symbols show experimental
means over five runs. Error bars indicate one standard deviation
in each quantity. Deviations between the experimental data and the model arise from experimental imperfections not accounted for in the model, such as RF field inhomogeneity, calibration errors, and relaxation effects. Among the measured points, the highest values
of $P_{\rm u}$ occur at $0.40\lesssim\eta\lesssim0.43$, close to
the ideal Otto value $\eta_{\rm Otto}\simeq0.444$.
The Supplemental Material shows how $P_{\rm u}$ varies with $\eta$
for both the TR and the unrescaled reference protocol in the theoretical model, where, 
over the durations considered there, $P_{\rm u}$ decreases as
$\eta$ approaches the ideal Otto value. In both cases,
$P_{\rm u}$ uses the combined duration of the two unitary strokes.

\textit{Conclusion.}
We implemented a time-rescaling (TR) shortcut on a nuclear magnetic
resonance platform to accelerate the expansion and compression strokes
of a spin quantum Otto engine. Starting from a reference protocol of
$800\,\mu\mathrm{s}$, we compared TR with uniform time compression
at the same physical stroke duration of $200\,\mu\mathrm{s}$.
The TR drive yielded a lower measured final infidelity relative
to the adiabatic target. In the Otto experiment, TR shortened each
unitary stroke by a factor of four relative to its unrescaled
reference. The highest measured unitary-time powers occurred at
efficiencies between $0.40$ and $0.43$, close to the ideal Otto
value $\eta_{\rm Otto}=4/9\simeq 0.444$. These results demonstrate that
modulating the existing radio-frequency controls can improve
state preparation at fixed stroke duration and support operation
near the ideal Otto efficiency with shortened unitary strokes.

\subsection*{Acknowledgements}
We acknowledge financial support from the Brazilian agencies: Coordenação de Aperfeiçoamento de Pessoal de Nível Superior (CAPES), financial code 001 and CNPq - Conselho Nacional de Desenvolvimento e Pesquisa, Grant 304028/2023-1. NGA and MHYM thank FAPESP Grant 2024/21707-0 and 2024/13689-1. AMS acknowledges support from FAPERJ (Grant no E-26/203.946/2024) and CNPq (306283/20)

\bibliographystyle{apsrev4-1}
\bibliography{References}

\end{document}